# An Open-Source GPU Monte Carlo Dose Engine for Proton and Carbon-Ion Broad-Beam and Minibeam Radiotherapy

Wei Wu[1,2], Quan Zhou[1,2], Pengbo He[1,2,4,*], Yuting Lin[3], Hao Gao[3,*], and Qiang Li[1,2,4,5,*]

[1]Institute of Modern Physics, Chinese Academy of Sciences, Lanzhou 730000, China

[2]University of Chinese Academy of Sciences, Beijing 100049, China

[3]Department of Radiation Oncology, University of Texas Southwestern Medical Center, Dallas 75235, USA

[4]Gansu Provincial Key Laboratory of Ion Beam Medicine Research, Lanzhou 730000, China

[5]State Key Laboratory of Heavy Ion Science and Technology, Institute of Modern Physics, Chinese Academy of Sciences, Lanzhou 730000, China

* Corresponding authors:

Qiang Li, Institute of Modern Physics, Chinese Academy of Sciences, Lanzhou 730000, China.

Email address: liqiang@impcas.ac.cn

Hao Gao, Department of Radiation Oncology, University of Texas Southwestern Medical Center, Dallas 75235, USA.

Email address: Hao.Gao2@utsouthwestern.edu

Pengbo He, Institute of Modern Physics, Chinese Academy of Sciences, Lanzhou 730000, China.

Email address: hepengbo@impcas.ac.cn

**Acknowledgments**

This study is jointly supported by the National Natural Science Foundation of China (Grant Nos. U26A2020 and 12375354), the Youth Innovation Promotion Association, Chinese Academy of Sciences (Grant No. Y2023113) and the Top Talents Project of Gansu Province in China (Grant No. 2023-9).

# Abstract

**Background:** Monte Carlo (MC) provides high dosimetric accuracy for proton and carbon-ion radiotherapy, especially in heterogeneous anatomy and minibeams with steep peak-to-valley gradients, but high cost limits CPU toolkits in high-statistics verification.

**Purpose:** To develop and validate MYGO (Monte Carlo for particle therapY on GPU for radiotherapy dOse calculation), an open-source C++20/SYCL GPU engine for proton and carbon-ion pencil beam scanning in broad-beam and copper multi-slit minibeam setups.

**Methods:** MYGO decouples physics modeling from GPU transport in two stages. Stopping power, CSDA range, energy straggling, Urban scattering, nuclear reaction rates, inelastic packages, and copper collimator/fragment data are extracted offline from OpenTOPAS 4.2.3/Geant4 11.3.2 into binary files. GPU transport uses device-resident tables, CT density scaling with Sternheimer corrections, analytical range inversion, and a four-stage queue-decoupled minibeam pipeline without Geant4. RTX A6000 accuracy and speed were tested against 56-thread TOPAS.

**Results:** In water, MYGO matched TOPAS within 0.11% (protons) and 0.08% (carbon ions) in distal 80% range, 1.10% and 0.39% in peak lateral Gaussian-core width, and reproduced minibeam peak-to-valley ratios. Across two head and one lung cases, local gamma pass rates were 99.85%-99.99% (1%/1 mm, broad-beam) and 98.14%-99.68% (3%/0.1 mm, minibeam). Speedups over 56-thread TOPAS were 99.9-119.8x, 633.1-1039.3x, 17.6-19.2x, and 108.8-123.2x. Across 1.0-0.05 mm in Head 1, runtime rose 2.53x and 2.76x, keeping 13.5-18.8x and 120.5-144.9x speedups.

**Conclusions:** MYGO matches OpenTOPAS/Geant4 dosimetry in water and clinical cases while delivering 1-3 orders of magnitude GPU speedup for proton and carbon-ion broad-beam and minibeam radiotherapy.

# 1. Introduction

Proton and carbon-ion radiotherapy offer highly conformal dose delivery by using Bragg peak characteristics of charged particles [1,2]. Accurate dose calculation is essential for predicting dose deposition in heterogeneous patient anatomy, particularly near tissue interfaces and steep dose gradients. Monte Carlo (MC) simulation provides a detailed description of particle transport, including electromagnetic interactions, multiple Coulomb scattering, nuclear reactions, and secondary particle production. General purpose MC toolkits such as Geant4 and TOPAS are therefore widely used for dose calculation, treatment plan verification, and radiotherapy research [3–6]. However, the substantial computational cost of conventional MC simulations remains a challenge for applications requiring large numbers of particle histories and repeated dose calculations.

Graphics processing units (GPUs) have enabled substantial acceleration of MC dose calculation through massively parallel particle transport. Early developments, including gPMC, demonstrated fast proton dose calculation using GPU oriented condensed history transport algorithms [7,8]. Subsequent GPU based MC engines incorporated detailed nonelastic nuclear modeling for protons [9,10] and extended condensed history and fragmentation tracking to carbon-ion therapy [11–13]. Cross-platform and open-source implementations such as goMC, goCMC, and MOQUI further demonstrated the feasibility of performing MC simulations across heterogeneous computing architectures [11,14,15]. These developments have substantially improved the computational efficiency of particle transport while maintaining agreement with established MC reference calculations. Nevertheless, the balance between transport accuracy, computational efficiency, and support for different particle species and irradiation configurations remains an important consideration in GPU based MC engine development.

Particle minibeam radiation therapy introduces additional requirements for dose calculation. Unlike conventional broad-beam irradiation, minibeam therapy delivers spatially fractionated dose distributions characterized by alternating high-dose peaks and low-dose valleys, which have been shown to spare normal tissues while preserving tumor control [16–18]. The resulting dose modulation is commonly quantified using the peak-to-valley dose ratio (PVDR), which varies with depth as particles undergo scattering and nuclear interactions. Multi-slit collimator generated minibeams also require modeling of particle interactions in high density collimator materials, including energy loss, angular deflection, and secondary particle production. Previous MC and dosimetric investigations have demonstrated the importance of accurately reproducing beamline geometry, collimator interactions, and lateral dose profiles for proton minibeam applications [19–25]. Extending efficient dose calculation to both proton and carbon-ion minibeams requires transport models capable of resolving these narrow spatial structures while accommodating the different scattering and fragmentation characteristics of the two particle species [26–29].

A unified computational framework supporting conventional broad-beam and minibeam irradiation would facilitate consistent dose calculation and validation across these treatment configurations. Such a framework must combine accurate electromagnetic and nuclear interaction modeling with efficient particle transport through both beamline components and patient specific heterogeneous geometries. These requirements motivate the development and systematic evaluation of GPU accelerated MC methods capable of handling multiple particle species and irradiation geometries.

In this study, we developed a Monte Carlo framework for particle therapy GPU dose engine (**M**onte Carlo for particle therap**Y** on **G**PU for radiotherapy d**O**se calculation, MYGO), an open-source C++20/SYCL GPU dose calculation engine for proton and carbon-ion broad-beam and minibeam radiotherapy. Specifically, MYGO makes three major contributions: (1) unified particle transport within a single framework covering both proton and carbon-ion radiotherapy across broad-beam and minibeam delivery; (2) explicit minibeam collimator transport modeling charged-particle energy loss, straggling, Urban multiple scattering, nuclear interactions, and multi-generation secondary fragment cascades through high-density copper multi-slit collimators; and (3) a modular physics and GPU execution architecture that decouples Geant4-derived binary physics packages from transport kernels and adopts a four-stage queue-decoupled parallelization strategy to mitigate thread divergence in minibeam calculations. The objective of this study was to establish the dosimetric accuracy and computational efficiency of MYGO across conventional and spatially fractionated proton and carbon-ion irradiation.

## 2. Methods and Materials

MYGO is a C++20/SYCL GPU accelerated Monte Carlo dose calculation engine for proton and carbon-ion pencil beam scanning irradiation, covering both broad-beam patient transport and copper multi-slit collimated minibeams. Rather than executing general purpose Geant4 transport kernels on the GPU, MYGO separates physics data generation from particle tracking into a two-stage workflow: Firstly, material and species-specific electromagnetic, scattering, and nuclear interaction data are extracted offline from Geant4 11.3.2 and OpenTOPAS 4.2.3 [3–6] and compiled into compact binary physics packages. Secondly, during GPU execution, particles are transported exclusively via device resident table lookup, polynomial density correction, analytical range inversion, and staged queue decoupled parallel kernels without invoking Geant4. The overall two-stage architecture and modular GPU transport pipeline of MYGO are illustrated in Fig. 1.

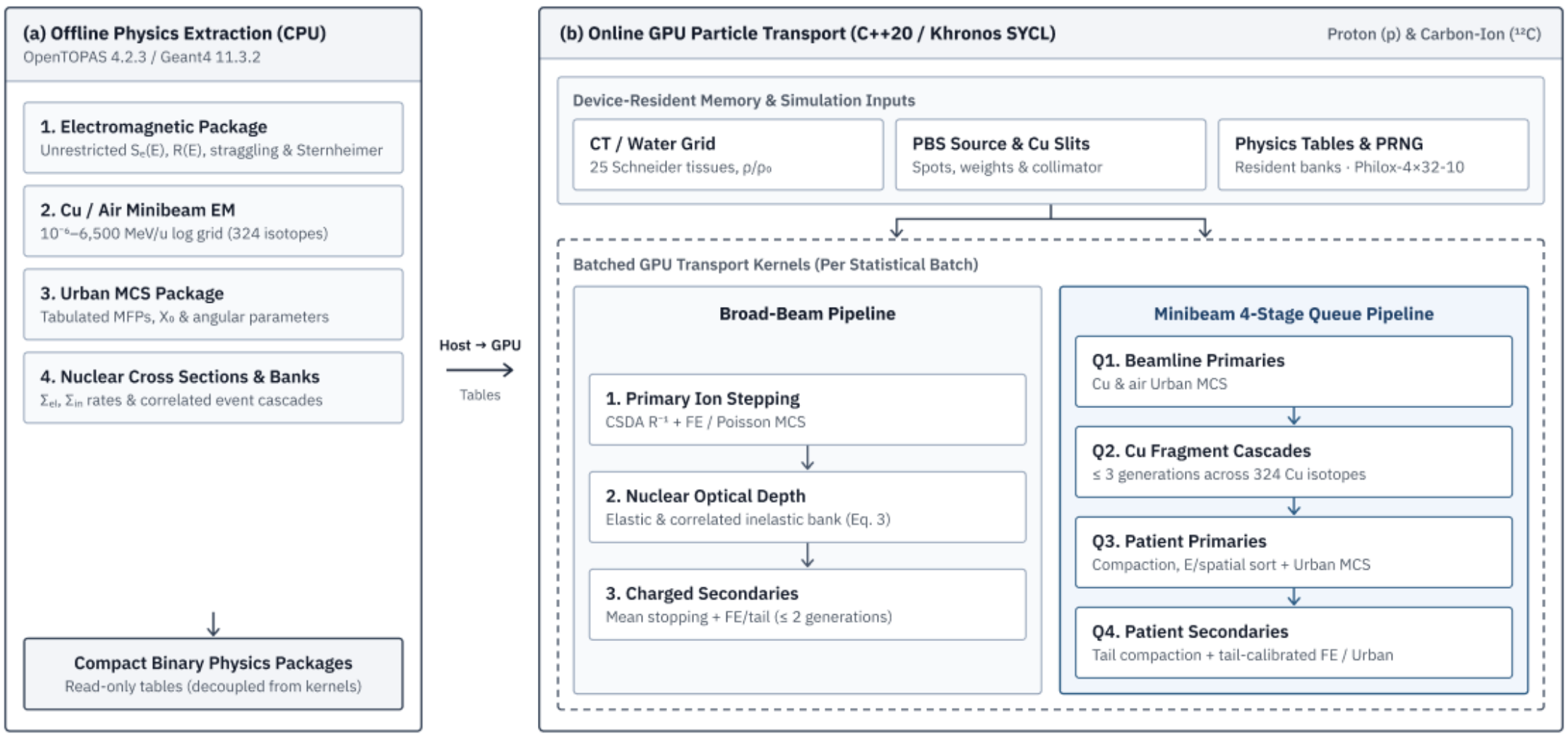

**Figure 1. Overall two-stage architecture of MYGO separating offline OpenTOPAS/Geant4 binary physics package extraction from online C++20/SYCL GPU particle transport, minibeam four-stage queue-decoupled execution, and runtime verification.**

## *2.1 Offline Physics Data Extraction and Binary Package Synthesis*

Dedicated OpenTOPAS/Geant4 extraction extensions and offline compilers generate four modular binary package families for water, Schneider CT tissues, copper, and air prior to GPU execution.

*Electromagnetic Package:* Explicit secondary electron and photon transport is omitted, and electronic ionization energy is deposited locally using unrestricted electronic stopping power with energy transfer cutoff $T_c = T_{max}$, where $T_{max}$ is the maximum kinetic energy transferable to a free electron in a single collision. Using a custom OpenTOPAS/Geant4 extension with the g4em-standard_opt4 module [4,30], unrestricted electronic stopping power $S_e(E)$, continuous slowing down approximation (CSDA) range $R(E)$, and native G4UniversalFluctuation and G4IonFluctuations dispersion parameters are extracted across 26 base compositions (water and 25 Schneider CT tissue compositions [31]) and 18 charged particle species. To handle continuous voxel mass densities in heterogeneous CT grids without storing discrete per-density tables on the device, each CT voxel is matched by Hounsfield unit to one of the 25 Schneider tissue compositions, scaled from the composition's nominal density $\rho_{\text{base}}$ to the actual voxel density $\rho$ by $\rho/\rho_{\text{base}}$, and supplemented with precomputed Sternheimer density effect parameters to correct high energy stopping power and range [32].

*Minibeam Related Electromagnetic Package:* For minibeam transport through the copper collimator and upstream air regions, a standalone Geant4 11.3.2 extractor with g4em-standard_opt4 module tabulates unrestricted electronic stopping power and native unrestricted straggling variances on a logarithmic energy grid from $10^{-6}$ to 6,500 MeV/u across all charged isotopes produced in copper nuclear reactions.

*Data-Driven Urban Multiple Scattering Packages:* Material and species-dependent Urban transport mean free paths, radiation lengths, and angular scattering parameters are extracted directly from Geant4 on dense logarithmic energy grids [33]. These tables include 52 ion species across water, 25 Schneider compositions, copper, air, and 324 copper-born charged fragment species.

*Nuclear Reaction Rate, Elastic, and Correlated Inelastic Packages:* Macroscopic nuclear elastic and inelastic interaction rates are extracted from OpenTOPAS across all 25 Schneider tissue compositions over 0.1–460.1 MeV/u with 0.5 MeV/u step and compiled into a binary rate table. Complete correlated inelastic final state events are captured via custom OpenTOPAS physics modules. QGSP_BIC_HP [34] is used for primary protons, FTFP_INCLXX [35] for primary carbon-ions, and G4IonBinaryCascadePhysics [34] for secondary fragments and copper cascades. All final state events are compiled into an event bank. Nuclear elastic isotope products and center of mass angular distributions are extracted for 18 projectiles across 26 materials and 13 target elements, paired with an unrestricted electronic plus nuclear stopping bank for unsupported and rare heavy target recoils and a dedicated copper fragment elastic library covering 324 species.

## *2.2 GPU Oriented Ion Transport Physics*

### *2.2.1 Continuous Energy Loss and Straggling*

In water and patient CT, continuous slowing down is evaluated from the electromagnetic package at the pre-step kinetic energy $E$ by scaling the local Schneider composition tables to the voxel mass density and applying the Sternheimer density effect correction [32]. For a true step length $l$, the CSDA range $R(E)$ and mean energy loss $\Delta\bar{\mathrm{E}}(E, l)$ satisfy

$$
\begin{aligned}
R(E) &= \int_0^E \frac{\mathrm{d}E'}{S_e(E')}, \\
\overline{\Delta E}(E, l) &= E - R^{-1}(\max\{R(E) - l, 0\}).
\end{aligned}
\tag{1}
$$

where $S_\mathrm{e}$ is the unrestricted electronic stopping power and $R^{-1}$ denotes the inverse range–energy relation. For short steps, all ions use a midpoint energy predictor corrector evaluating stopping power at $E - 0.5S_\mathrm{e}(E)l$. When the trial loss exceeds the native linear loss fraction threshold or exhausts the residual range, the mean energy loss is computed via Eq. (1). Primary energy loss straggling is sampled on the GPU using an unrestricted implementation adapted from G4UniversalFluctuation (protons at all energies and carbon-ions above the 59.6 MeV/u Geant4 crossover energy) and G4IonFluctuations (carbon-ions below 59.6 MeV/u). For each non-terminating primary step, the sampled stochastic loss replaces the mean loss and is bounded by the pre-step kinetic energy, whereas range terminating steps deposit the residual kinetic energy. Charged secondary fragments use the finite step mean electronic loss without straggling while retaining stochastic multiple scattering and nuclear interactions.

### *2.2.2 Multiple Coulomb Scattering*

For the primary particles and secondary fragments of broad-beam transport and the secondary fragments of minibeams produced in patient volume represented by CT, MCS combines a correlated Gaussian Fermi–Eyges (FE) [36] core with independently sampled rare large angle tails. Over a homogeneous sub-step of length $L$, the bivariate normal covariance of transverse angular deflection $\Delta\theta$ and lateral displacement $\Delta x$ in each orthogonal plane is

$$\mathrm{Cov}\begin{pmatrix} \Delta\theta \\ \Delta x \end{pmatrix} = T_{\mathrm{eff}} \begin{pmatrix} L & L^2/2 \\ L^2/2 & L^3/3 \end{pmatrix} \tag{2}$$

where $T_{\mathrm{eff}}$ is the Rossi–Greisen core scattering power evaluated at the sub-step midpoint energy using the local Schneider radiation length $X_0$ and effective scattering energy $E_{\mathrm{s}}$ [37], and correlated ($\Delta\theta$, $\Delta x$) pairs are sampled via Cholesky decomposition of Eq. (2) in the local particle frame before rotation into global coordinates. Rare large angle tail events are sampled independently from a Poisson distribution whose interaction rate scales inversely with $X_0$ relative to water. Each tail event occurs at a uniformly sampled path position along the sub-step, applying a transverse Gaussian angular kick together with its small angle lateral lever arm displacement to the sub-step endpoint. For light ions ($^1\mathrm{H}$–$^4\mathrm{He}$), $E_{\mathrm{s}}$ and the tail parameters are piecewise linearly interpolated from Geant4 water calibrations at 50, 150, and 300 MeV/u, whereas carbon-ions and heavier fragments use fixed water calibrated parameters with $E_{\mathrm{s}} = 9.9$ MeV, nominal tail rate 0.0025 $\mathrm{mm}^{-1}$, and $E_{\mathrm{tail}} = 2.4$ MeV. Steps exceeding the scattering sub-segment limit are subdivided automatically. Conversely, minibeam primary ions in water and CT, as well as charged secondaries in water minibeams, use a GPU Urban MCS implementation that queries the tabulated Urban parameters scaled linearly by the local density ratio, jointly sampling angular deflection and lateral displacement [33].

### *2.2.3 Nuclear Interactions*

Nuclear elastic and inelastic interactions are sampled using a shared optical depth scheme [7,11,12,38,39]:

$$
\begin{aligned}
\tau &= -\ln U, \\
\Delta\tau &= \left[\Sigma_{\mathrm{el}}(E;\rho) + \Sigma_{\mathrm{in}}(E;\rho)\right] l.
\end{aligned}
\tag{3}
$$

where $\tau$ is the sampled dimensionless optical depth to the next nuclear interaction, $U \in (0, 1)$ is a uniform random number, $\Delta\tau$ is the optical depth accumulated over a true step length $l$, and $\Sigma_{\mathrm{el}}(E; \rho)$ and $\Sigma_{\mathrm{in}}(E; \rho)$ are the macroscopic nuclear elastic and inelastic interaction rates, respectively, at kinetic energy $E$ and local voxel mass density $\rho$. The residual optical depth from Eq. (3) is preserved across material boundaries. At a nuclear collision vertex, the reaction channel and target nucleus are selected proportionally to macroscopic rates. Elastic scattering draws center of mass scattering angles from the extracted distributions and solves outgoing momenta via relativistic two body kinematics. Registered charged recoils enter transport, whereas unsupported heavy target recoils slow continuously. Inelastic reactions select neighboring incident energy nodes in Nuclear Inelastic Packages with linear interpolation probabilities, uniformly draw a complete correlated event, and apply a common random azimuthal rotation to all products. Charged products above 0.1 MeV are transported up to a maximum inelastic cascade depth of two generations in water and patient CT. Sub-cutoff charged products and vertex deposits are scored locally, while neutral products and unsupported species are recorded as untracked energy.

### *2.2.4 Step Control and Boundary Coupling*

At each transport step, the admissible step length is determined by the shortest of several competing constraints: the electromagnetic step limit, multiple Coulomb scattering sub-step limits, the distance to the next voxel or material boundary, the sampled nuclear interaction distance, and region-specific maximum step caps. These hard step caps are user-defined and set at 1.0 mm for broad-beam water/CT transport, 0.5 mm for minibeam water/CT transport, 0.2 mm for slit air, and 0.05 mm within the copper collimator by default. Particle histories are terminated upon exhausting their residual range, falling below a total kinetic energy cutoff of 0.1 MeV, or exiting the simulation geometry.

## *2.3 Minibeam Collimator Modeling*

In minibeam mode, a stationary multi-slit copper collimator and downstream air gap are explicitly modeled between the virtual source and the phantom or patient CT entrance, defined by block dimensions, thickness, slit count, slit width, center-to-center distance ($d_{ctc}$), slit length, lateral phase offset, azimuthal rotation, and axial coordinates. Two clinical collimator designs were evaluated: a 60 mm-thick copper block with 15 slits (0.5 mm width, 3.6 mm $d_{ctc}$, 50 mm length) for proton minibeams, and a 100 mm-thick copper block with 17 slits (0.7 mm width, 3.0 mm $d_{ctc}$, 100 mm length) for carbon-ion minibeams.

Charged particles traversing copper and air query the Minibeam Related Electromagnetic Package: mean electronic loss is computed linearly as $S_e(E)l$ when $S_e(E)l \leq 0.02E$ and by analytical piecewise linear CSDA range inversion otherwise. Primary ions apply the shared Universal/Ion fluctuation engine, whereas charged fragments use mean electronic stopping without straggling. Upstream electronic losses are recorded in a separate beamline energy ledger. Copper nuclear elastic scattering and copper inelastic cascades are simulated up to three generations, with all 324 copper-born charged fragment species using species resolved elastic and inelastic tables.

## *2.4 GPU Parallel Implementation and Runtime Verification*

MYGO is implemented in C++20 using Khronos SYCL, targeting NVIDIA GPUs through the oneAPI Unified Runtime CUDA backend and designed for portability across other

GPU architectures supporting SYCL. Four specialized primary transport pipelines operate alongside a generic ion pipeline and shared multispecies secondary kernels, keeping all physics packages resident in GPU memory across statistical batches.

Following particle level parallelism [7], minibeam execution mitigates SIMT warp/subgroup divergence caused by collimator absorption, nuclear branching, and heterogeneous track lifetimes by decoupling transport into four sequential global memory queue stages: (1) upstream beamline primary transport through the collimator and air gap, writing surviving primaries to a patient entry checkpoint queue and pushing copper-born fragments into upstream child queues; (2) upstream copper fragment cascade transport across up to three generations; (3) patient primary transport, applying entrance compaction, 16 bucket entrance energy sorting for protons, and optional counting sort spatial/material reordering; and (4) patient secondary fragment transport in fixed step segments with tail queue compaction when active track occupancy drops below threshold. Counter-based Philox-4×32-10 streams [40], paired with domain separated 64-bit step keys and SplitMix64 [41] high-24-bit uniforms for primary straggling, provide deterministic, schedule independent random sequences per batch, spot, history, descendant identity, and step counter. Each batch executes automated runtime audits verifying complete track termination, zero queue overflow, in domain physics queries, finite non-negative voxel doses, and full energy balance closure across all transport stages.

## *2.5 Validation Against TOPAS and Performance Benchmarking*

MYGO was validated against matched OpenTOPAS 4.2.3 / Geant4 11.3.2 [3–6] reference simulations scoring DoseToMedium. The reference physics list comprised *g4em-standard_opt4*, *g4h-phy_QGSP_BIC_HP*, *g4decay*, g4ion-*inclxx*, *g4h-elastic_HP*, *g4stopping*, and *g4radioactivedecay*, supplemented by *CarbonIonElasticPhysics* for carbon-ion simulations and *AllChargedUrbanPhysics* for minibeam simulations. Paired calculations used identical beam optics, spot positions and weights, integer spot history allocations, Schneider CT material assignments, collimator geometries, and incident history counts. To quantify minibeam specific accuracy across patient geometries, mean peak dose and mean interior valley dose were computed from each depth dependent lateral profile over collimated peaks and interior valley minima between adjacent peaks. The PVDR was defined as the ratio of mean peak dose to mean valley dose. Relative errors were calculated as $(\mathrm{D_{MYGO}} - \mathrm{D_{TOPAS}}) / \mathrm{D_{TOPAS}}$.

Basic transport accuracy in homogeneous water was evaluated using integrated depth dose (IDD) distributions via distal 80% range $R_{80}$, and lateral Gaussian-core beam widths $\sigma_{\mathrm{x}}$. Water minibeam transport was evaluated using PVDR and lateral dose profiles at 20 and 120 mm depths. Patient specific validation used two head CT cases and one lung CT case on a $0.5 \times 0.5 \times 2$ $\mathrm{mm}^3$ dose grid across all delivery combinations, with all clinical plans prescribed to a physical dose of 4 Gy. 3D local gamma analysis was performed with trilinear interpolation of MYGO dose around TOPAS reference points inside the BODY contour [42], using a 0.1 mm search step for broad-beam with 10% reference maximum dose threshold and a 0.02 mm search step for minibeam with 0.4 Gy threshold. Across the same BODY gamma evaluation masks, voxel level MC statistical uncertainty was quantified using the $1\sigma$ relative standard error ($\sigma / D_{\mathrm{TOPAS}}$) and summarized as the root mean square relative standard error (SE RMS) across all evaluated voxels. Computational performance was evaluated by steady state primary history throughput on an NVIDIA RTX A6000 GPU relative to matched TOPAS CPU runs on a dual socket Intel Xeon Gold 6330 system using 56 CPU threads.

Computational scaling across scoring grid resolutions was evaluated for both 56 threads TOPAS CPU simulations and NVIDIA RTX A6000 GPU calculations in an 11-slice slab of the Head 1 case using $6 \times 10^7$ proton histories and $3 \times 10^7$ carbon-ion histories. Five voxel dimensions (1.0, 0.5, 0.25, 0.1, and 0.05 mm) were tested at a fixed slice thickness of 2.0 mm, using identical random seeds within each particle species on the GPU.

# 3. Results

## 3.1 *Pencil Beam Transport in Water*

Figure 2 compares the IDD distributions calculated by MYGO and TOPAS for proton beams at 80, 110, and 150 MeV and carbon-ion beams at 100, 200, and 300 MeV/u. Close agreement was observed in the Bragg peak positions, distal dose falloffs, and overall depth dose shapes. The absolute differences in distal 80% dose range $R_{80}$ were 0.055–0.060 mm for protons and 0.0004–0.020 mm for carbon-ions, corresponding to relative deviations below 0.11% and 0.08%, respectively. The post Bragg peak fragmentation tails of carbon-ions were also reproduced by MYGO.

Figure 3 compares the depth dependent lateral Gaussian core widths $\sigma_x$ for 150 MeV protons and 300 MeV/u carbon-ions in water, showing close agreement throughout the evaluated depth ranges. The maximum absolute differences in $\sigma_x$ were 0.057 mm (1.10%) for protons and 0.015 mm (0.39%) for carbon-ions, evaluated at common depths up to the corresponding TOPAS $R_{80}$. The largest proton discrepancy occurred near the distal end of range, whereas the carbon-ion difference remained below 0.4% across the evaluated depths.

## 3.2 *Minibeam Dosimetry in Water*

Figure 4 compares the depth dependent PVDRs and lateral dose profiles calculated by MYGO and TOPAS for 150 MeV proton and 250 MeV/u carbon-ion minibeams in water. Close agreement was observed between the two calculations in both PVDR evolution and lateral dose distributions.

For proton minibeams, the PVDR decreased from approximately 7.2 near the water surface to unity beyond 100 mm, indicating a progressive loss of spatial dose modulation. Accordingly, the lateral profiles showed well separated dose peaks at 20 mm depth but an almost uniform distribution at 120 mm. In contrast, carbon-ion minibeams exhibited a more gradual decrease in PVDR, from approximately 8.3 near the surface to 3.5 at 120 mm, retaining distinct peak–valley structures at both evaluated depths. MYGO closely reproduced the TOPAS peak positions, amplitudes, and valley doses for both particle species, including the gradual merging of proton minibeams with increasing depth.

## 3.3 *Patient Specific Dose Validation*

Figures 5 and 6 compare patient specific dose distributions calculated by MYGO and TOPAS for proton and carbon-ion broad-beam and minibeam treatments, respectively, in two head cases and one lung case. For broad-beam irradiation, MYGO reproduced the overall dose distributions predicted by TOPAS, including the high dose regions, lateral field boundaries, and distal dose falloffs. The signed dose difference maps showed relatively small discrepancies across the evaluated treatment regions, with localized variations near steep dose gradients.

For minibeam irradiation, MYGO reproduced the spatially modulated dose distributions generated by the copper multi-slit collimators. The alternating peak–valley patterns remained visible within the treatment fields, with close spatial correspondence between MYGO and TOPAS across the three patient geometries. Local dose differences were most apparent along the modulated beam regions and near field boundaries, where steep dose gradients increased sensitivity to small spatial and dosimetric deviations.

Quantitative agreement was assessed using 3D local gamma analysis in Table 1. For broad-beam calculations, the 1%/1 mm gamma passing rates ranged from 99.85% to 99.99% across the six patient–particle combinations. For minibeam calculations, passing rates ranged from 99.41% to 99.97% at 3%/0.2 mm and from 98.14% to 99.68% at 3%/0.1 mm. These results indicate close agreement between MYGO and TOPAS for both conventional and spatially fractionated dose distributions. Depth dependent lateral profiles shown in Fig. 7 were further examined to assess the preservation of minibeam peak–valley structures in heterogeneous patient geometries.

To further evaluate the preservation of spatial dose modulation in heterogeneous anatomy, lateral dose profiles were extracted at three depths in the representative head case 1. For proton minibeams, the initially distinct peak–valley structure became progressively less pronounced with increasing depth, whereas the carbon-ion profiles retained residual spatial modulation in the deeper region. MYGO closely reproduced the TOPAS profiles for both particle species, including peak positions, valley doses, and the overall lateral dose envelope. The complete depth-dependent lateral profile comparisons for the remaining patient cases are provided in the Fig. S1.

Table 2 summarizes the quantitative peak dose, interior valley dose, and PVDR comparisons between MYGO and TOPAS at all three evaluated depths across three cases. Across all 18 patient species depth profiles, MYGO closely reproduced TOPAS peak and valley doses within −0.45% to +0.88% and −1.26% to +0.40%, respectively, yielding PVDR deviations within −1.26% to +1.54% across heterogeneous head and lung anatomies.

Across all 12 clinical plans, voxel level $1\sigma$ statistical uncertainties within the gamma evaluation masks remained low and closely matched between both engines, with SE RMS values of 0.47%–0.88% for MYGO and 0.47%–0.87% for TOPAS, well below the 1% and 3% gamma dose difference tolerances. Detailed case-wise results were shown in Table S1 and Fig. S2.

## 3.4 *Computational Performance*

Table 3 summarizes the computational performance of MYGO on an NVIDIA RTX A6000 GPU compared with TOPAS CPU calculations across the three patient cases. For proton broad-beam simulations, MYGO achieved throughputs of $744.0–973.5 \times 10^3$ histories/s, corresponding to speedups of 99.9–119.8 over TOPAS. Carbon-ion broad-beam simulations achieved throughputs of $242.9–301.4 \times 10^3$ histories/s, with speedups ranging from 633.1 to 1039.3. For minibeam simulations, GPU throughputs were $452.3–496.3 \times 10^3$ histories/s for protons and $118.3–149.1 \times 10^3$ histories/s for carbon-ions, corresponding to speedups of 17.6–19.2 and 108.8–123.2, respectively.

The GPU calculation times ranged from 2.1 to 9.8 min for broad-beam simulations and from 33.6 to 140.9 min for minibeam simulations, depending on the particle species, patient geometry, and number of simulated histories. Across the evaluated configurations, carbon-ion transport exhibited lower GPU throughput than proton transport, while yielding substantially larger speedup factors relative to TOPAS CPU calculations. Minibeam simulations generally showed lower throughput than their corresponding broad-beam configurations, consistent with the additional computational demands of collimator transport and secondary particle tracking.

Table 4 compares the 56 threads TOPAS CPU and NVIDIA RTX A6000 runtimes across all five Head 1 grid resolutions. Refining voxel dimensions from 1.0 to 0.05 mm increased the voxel count from 581,647 to 231,643,500. Across this range, TOPAS CPU runtime increased from 33.83 to 67.71 min for protons and from 7.76 to 20.12 h for carbon-ions, while RTX A6000 runtime increased from 1.99 to 5.03 min for protons and from 3.63 to 10.02 min for carbon-ions. Overall, MYGO achieved speedups of 13.5–18.8 for proton minibeams and 120.5–144.9 for carbon-ion minibeams across all five voxel resolutions.

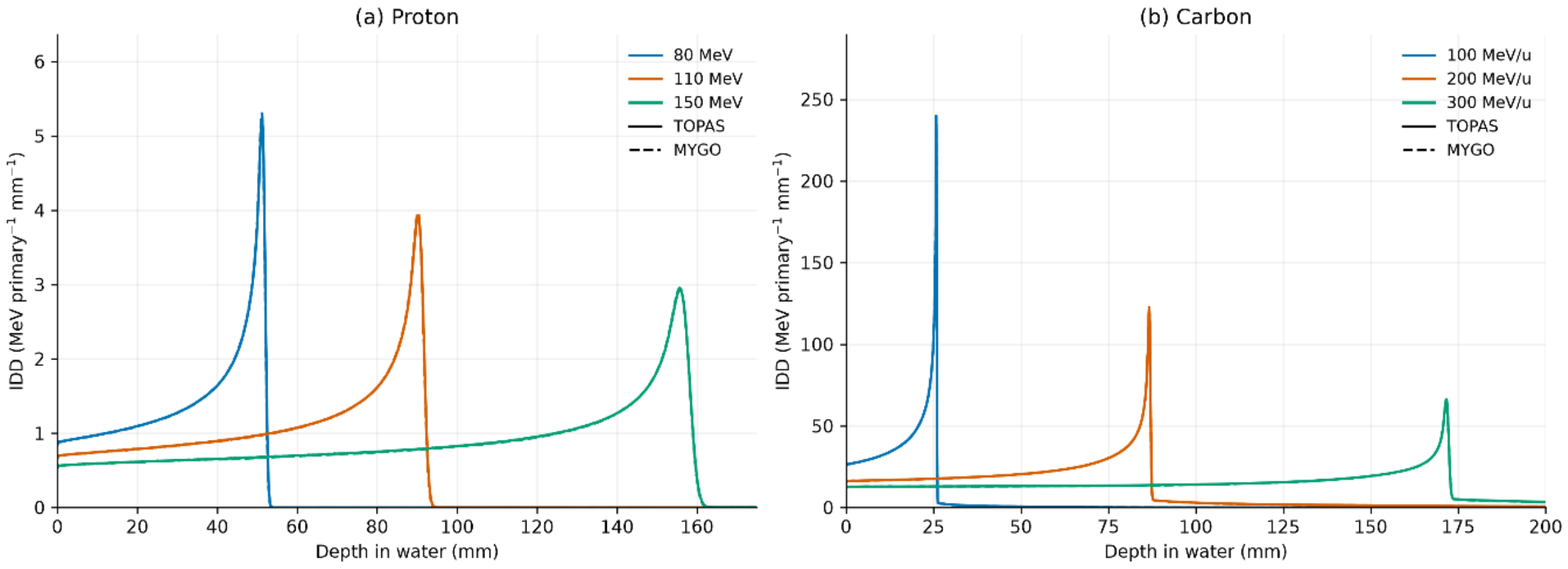

**Figure 2. Integrated depth dose distributions of proton (80, 110, and 150 MeV) and carbon-ion (100, 200, and 300 MeV/u) pencil beams in water, comparing MYGO with TOPAS.** (a) Proton IDDs at 80, 110, and 150 MeV. (b) Carbon-ion IDDs at 100, 200, and 300 MeV/u. Solid and dashed lines represent TOPAS and MYGO, respectively.

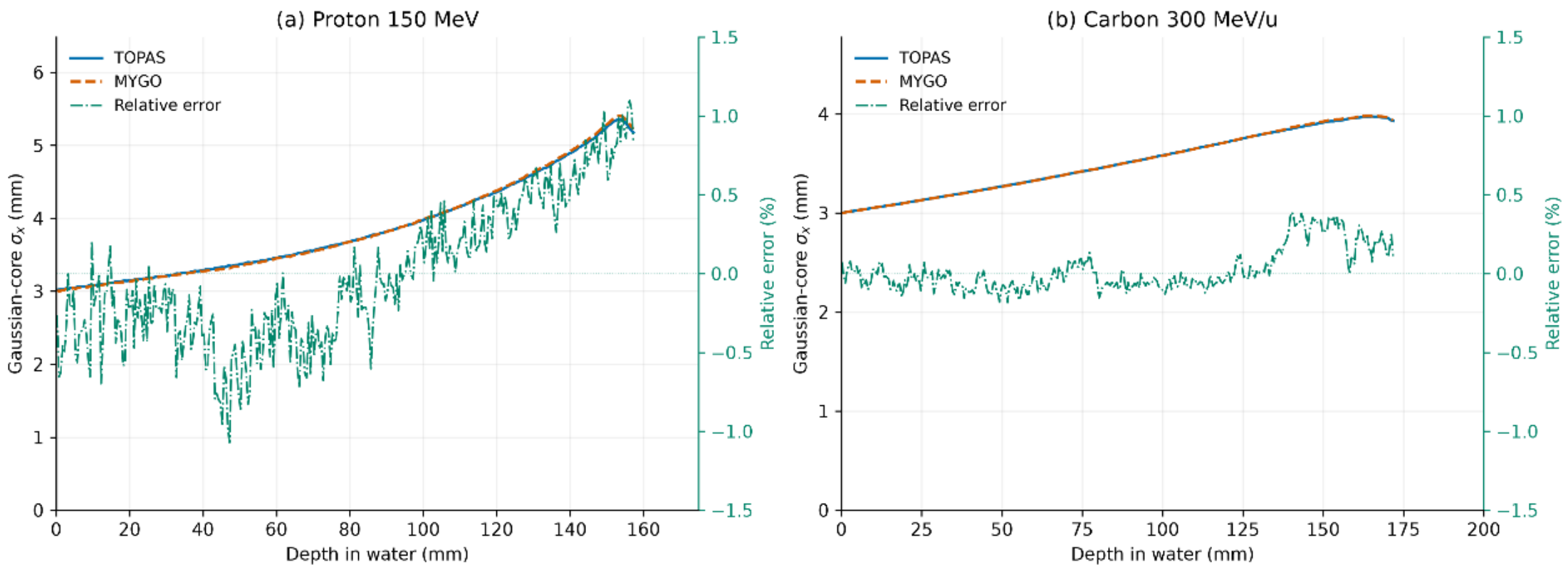

**Figure 3. Depth dependent lateral Gaussian-core width $\sigma_x$ for 150 MeV proton and 300 MeV/u carbon-ion pencil beams in water.** (a) 150 MeV proton beam. (b) 300 MeV/u carbon-ion beam. Solid and dashed lines represent TOPAS and MYGO, respectively; green lines indicate relative differences.

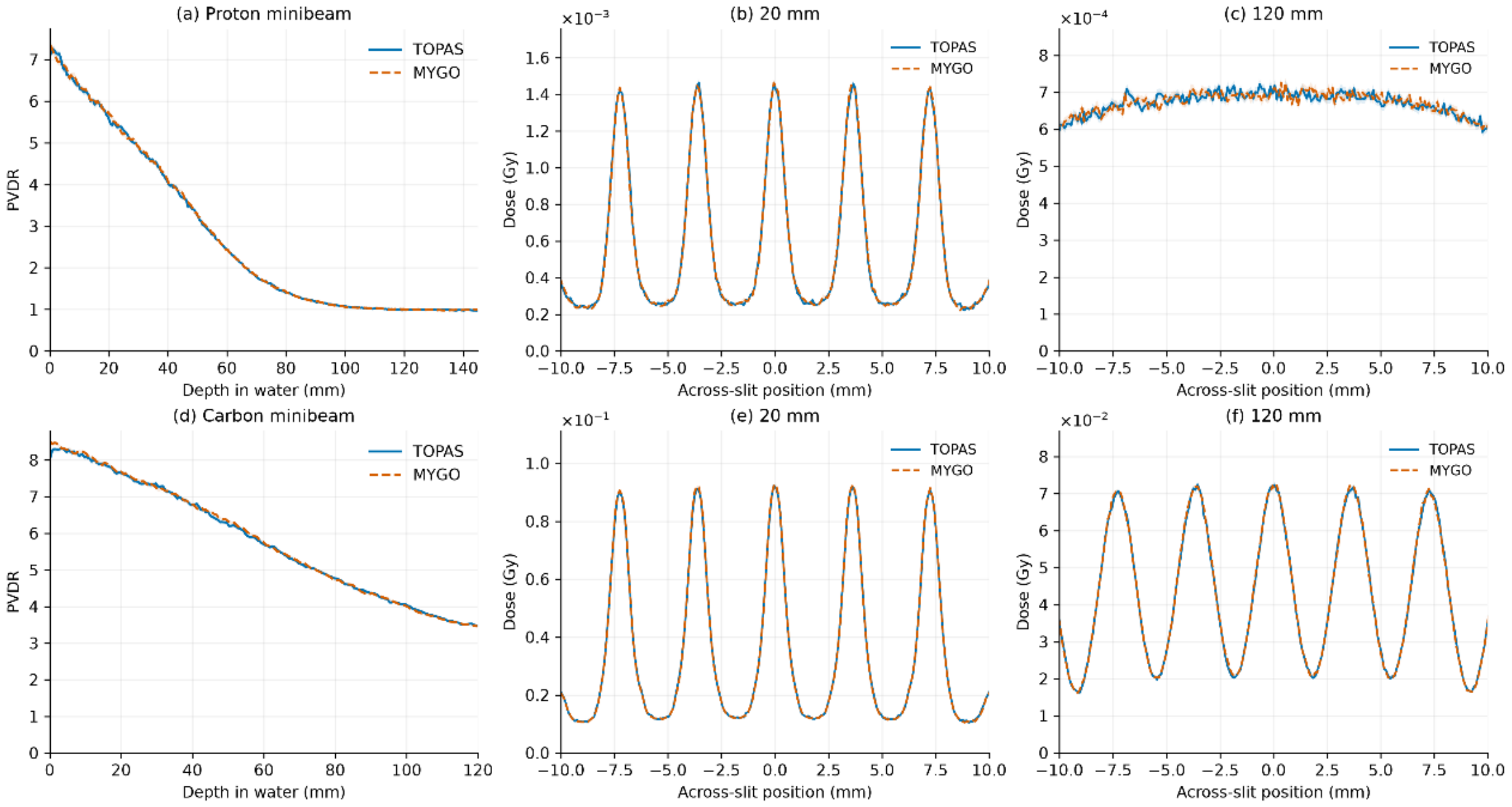

**Figure 4. Comparison of PVDR and lateral dose profiles in water between MYGO and TOPAS for 150 MeV proton and 250 MeV/u carbon-ion minibeams.** (a, d) PVDR as a function of depth for proton and carbon-ion minibeams, respectively. (b, c) Proton lateral dose profiles at depths of 20 and 120 mm. (e, f) Corresponding carbon-ion lateral dose profiles at the same depths. Solid blue lines represent TOPAS, and dashed orange lines represent MYGO.

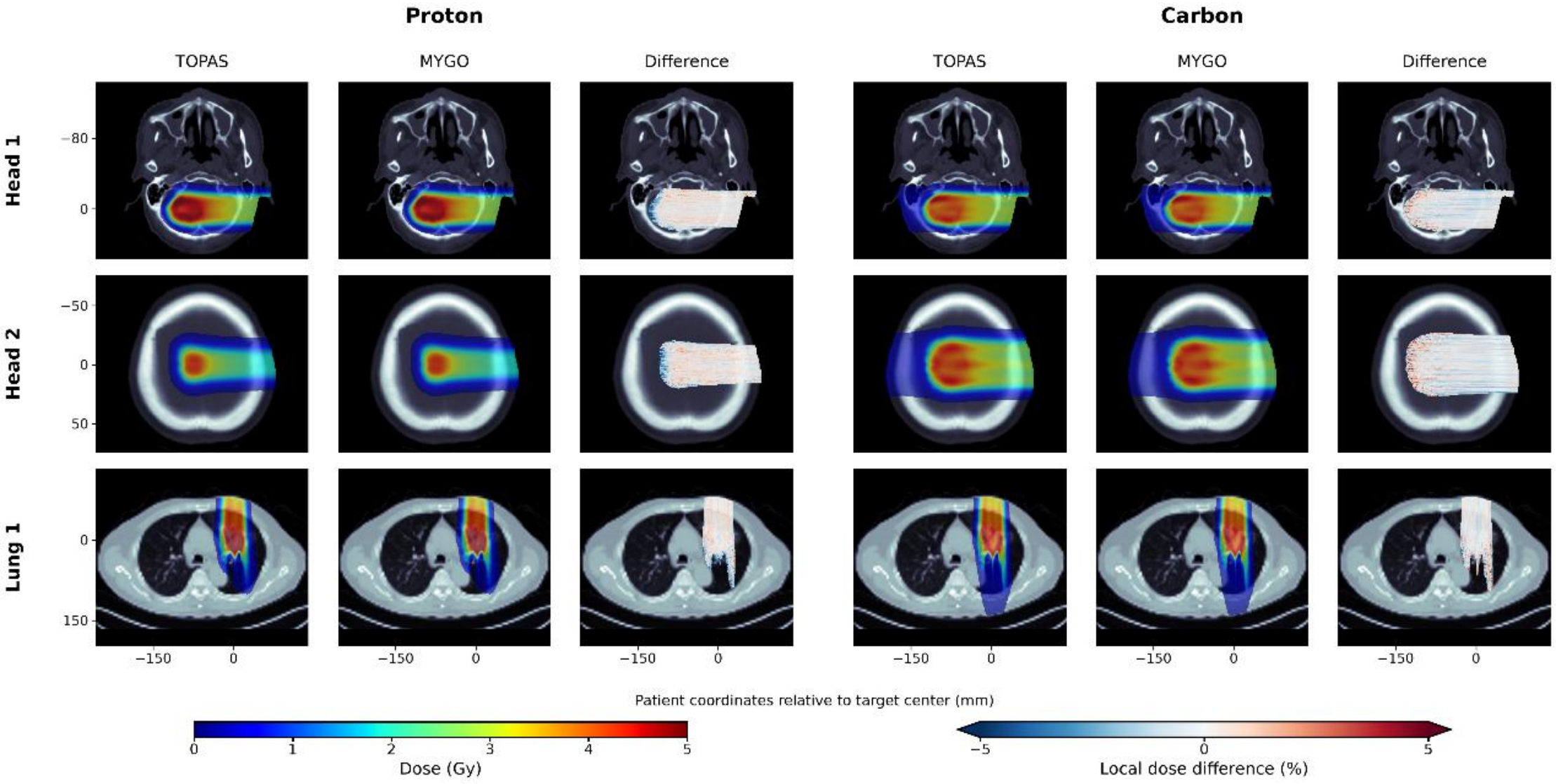

**Figure 5. Comparison of proton and carbon-ion broad-beam dose distributions calculated by TOPAS and MYGO for three patient cases.** Rows correspond to Head 1, Head 2, and Lung 1, respectively. The left three columns show proton calculations, and the right three columns show carbon-ion calculations. Within each particle group, the panels display the TOPAS reference dose, MYGO dose, and local dose difference. Dose distributions are displayed on a 0–5 Gy color scale, with higher values saturated.

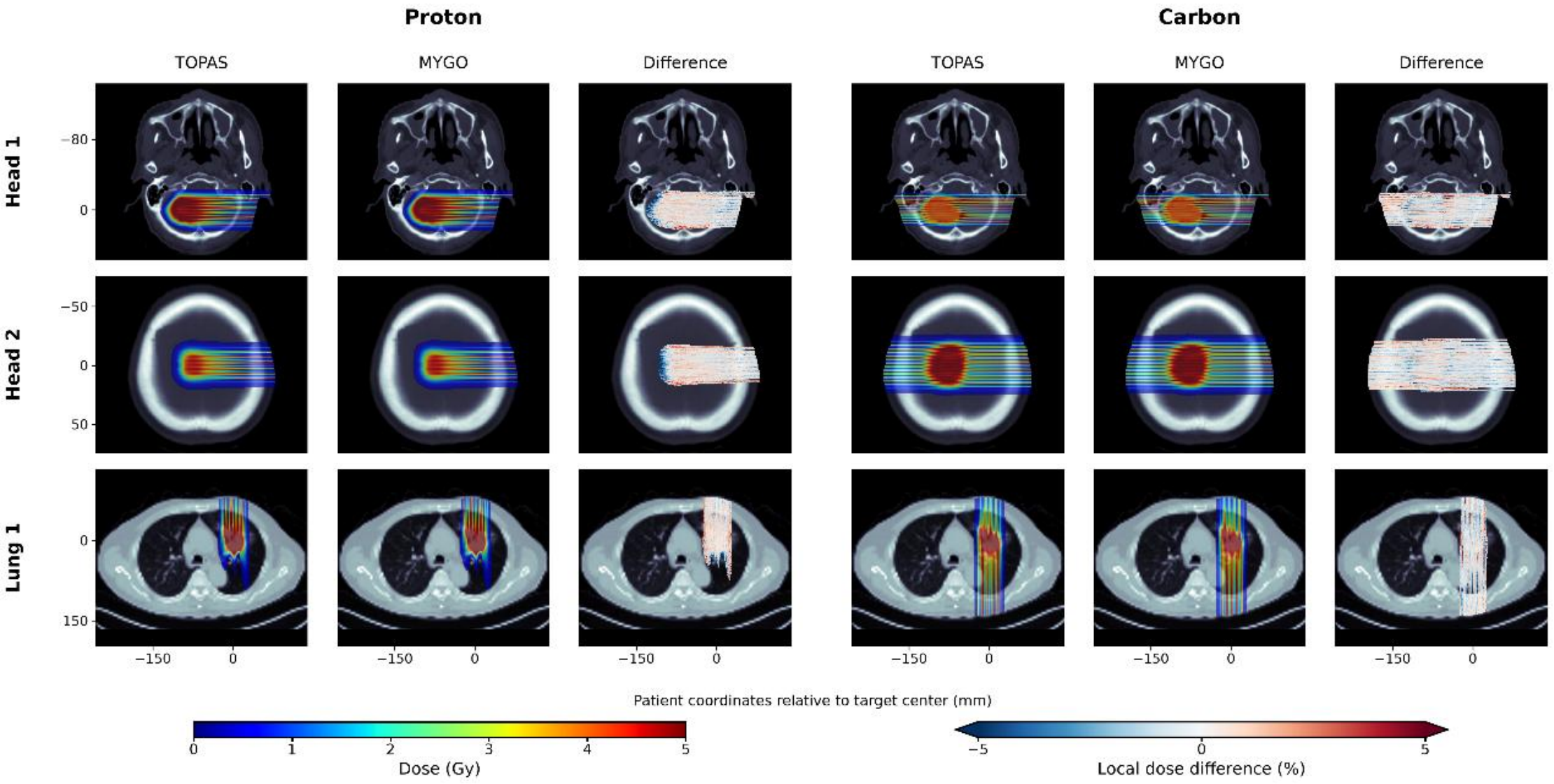

**Figure 6. Comparison of proton and carbon-ion minibeam dose distributions calculated by TOPAS and MYGO for three patient cases.** Rows correspond to Head 1, Head 2, and Lung 1, respectively. The left three columns show proton calculations, and the right three columns show carbon-ion calculations. Within each particle group, the panels display the TOPAS reference dose, MYGO dose, and local dose difference. Dose distributions are displayed on a 0–5 Gy color scale, with higher values saturated.

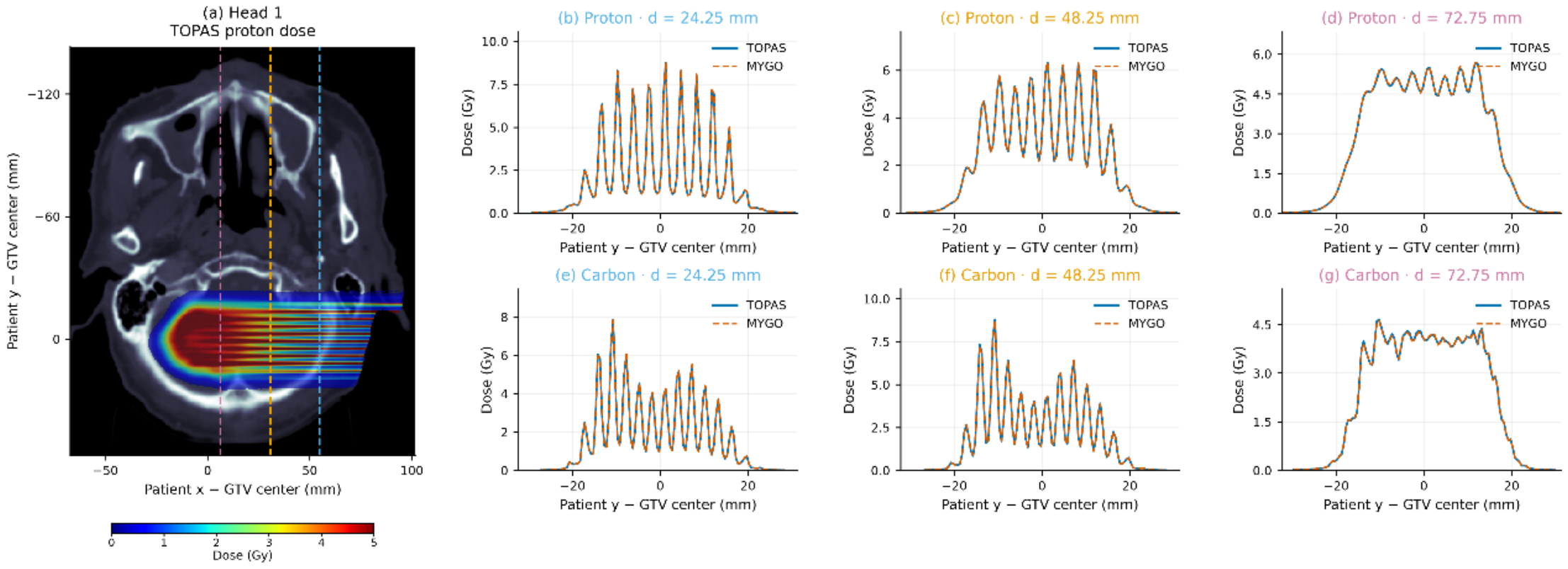

**Figure 7. Depth dependent lateral dose profiles for proton and carbon-ion minibeam plans in the representative Head 1 case**. (a) Patient CT with the TOPAS proton dose distribution overlaid, indicating the three profile extraction locations at depths of 24.2, 48.2, and 72.8 mm along the reference beam direction. (b–d) Proton lateral dose profiles at the three corresponding depths. (e–g) Carbon-ion lateral dose profiles extracted at identical physical coordinates. Solid blue lines represent TOPAS, and dashed orange lines represent MYGO. All profiles are expressed in absolute dose (Gy) and plotted relative to the isocenter.

**Table 1. Clinical case across all plans gamma passing rates.**

| Case | Beam | Broad-beam 3%/3 mm | Broad-beam 1%/1 mm | Minibeam 3%/0.2 mm | Minibeam 3%/0.1 mm |
| --- | --- | --- | --- | --- | --- |
| Head 1 | Proton | 100.00% | 99.99% | 99.83% | 98.59% |
| | Carbon | 100.00% | 99.85% | 99.41% | 98.73% |
| Head 2 | Proton | 100.00% | 99.99% | 99.97% | 99.06% |
| | Carbon | 100.00% | 99.91% | 99.87% | 99.68% |
| Lung 1 | Proton | 100.00% | 99.86% | 99.51% | 98.14% |
| | Carbon | 100.00% | 99.94% | 99.51% | 98.70% |

**Table 2. Quantitative minibeam peak dose, interior valley dose, and PVDR agreement between TOPAS (T) and MYGO (M) at the three evaluated depths (25%, 50%, and 75% central-axis target path) across all three patient cases.** Relative differences ((M − T) / T) are calculated from unrounded mean values.

| Case | Beam | Depth (mm) | Mean peak T / M (Gy) | Peak diff. | Mean valley T / M (Gy) | Valley diff. | PVDR T / M | PVDR diff. |
| --- | --- | --- | --- | --- | --- | --- | --- | --- |
| Head 1 | Proton | 24.25 | 6.90 / 6.94 | +0.64% | 1.06 / 1.05 | -0.83% | 6.50 / 6.60 | +1.49% |
| | | 48.25 | 5.55 / 5.57 | +0.44% | 2.22 / 2.22 | +0.10% | 2.50 / 2.51 | +0.34% |
| | | 72.75 | 5.39 / 5.41 | +0.28% | 4.57 / 4.59 | +0.40% | 1.18 / 1.18 | -0.13% |
| | Carbon | 24.25 | 4.69 / 4.70 | +0.03% | 1.00 / 1.00 | -0.78% | 4.67 / 4.71 | +0.82% |
| | | 48.25 | 5.11 / 5.09 | -0.40% | 1.34 / 1.34 | +0.20% | 3.81 / 3.79 | -0.61% |
| | | 72.75 | 4.32 / 4.26 | -1.22% | 3.72 / 3.72 | +0.04% | 1.16 / 1.15 | -1.26% |
| Head 2 | Proton | 18.75 | 5.03 / 5.06 | +0.60% | 0.63 / 0.62 | -0.81% | 8.01 / 8.12 | +1.42% |
| | | 37.25 | 4.20 / 4.22 | +0.54% | 1.18 / 1.17 | -0.43% | 3.56 / 3.60 | +0.98% |
| | | 55.75 | 3.67 / 3.69 | +0.55% | 2.60 / 2.61 | +0.34% | 1.41 / 1.41 | +0.21% |
| | Carbon | 18.75 | 3.28 / 3.29 | +0.25% | 0.66 / 0.66 | -0.72% | 4.93 / 4.98 | +0.98% |
| | | 37.25 | 3.50 / 3.50 | +0.01% | 0.91 / 0.90 | -0.72% | 3.85 / 3.88 | +0.74% |
| | | 55.75 | 4.09 / 4.08 | -0.37% | 2.73 / 2.70 | -1.20% | 1.50 / 1.51 | +0.84% |
| Lung 1 | Proton | 26.25 | 8.08 / 8.15 | +0.88% | 1.57 / 1.56 | -0.44% | 5.15 / 5.22 | +1.32% |
| | | 52.25 | 5.50 / 5.54 | +0.72% | 3.12 / 3.12 | -0.11% | 1.76 / 1.78 | +0.83% |
| | | 78.25 | 5.74 / 5.77 | +0.53% | 5.13 / 5.15 | +0.27% | 1.12 / 1.12 | +0.26% |
| | Carbon | 26.25 | 3.06 / 3.07 | +0.26% | 1.04 / 1.03 | -1.26% | 2.95 / 3.00 | +1.54% |
| | | 52.25 | 3.53 / 3.52 | -0.33% | 1.99 / 1.98 | -0.84% | 1.77 / 1.78 | +0.51% |
| | | 78.25 | 4.80 / 4.78 | -0.38% | 4.09 / 4.09 | -0.11% | 1.17 / 1.17 | -0.27% |

**Table 3. Computational performance of TOPAS and MYGO for proton and carbon-ion broad-beam and minibeam simulations in three patient cases.** The number of simulated primary histories is expressed in millions ($10^6$). Throughput is expressed in thousands of simulated primary histories per second ($10^3$ histories/s). GPU acceleration factors were calculated as the ratio of MYGO GPU throughput to TOPAS CPU throughput for the corresponding simulation configuration.

| Modality | Case | Primary histories ($\times 10^6$) | TOPAS CPU ($\times 10^3$ hist/s) | CPU time (h) | RTX A6000 ($\times 10^3$ hist/s) | GPU time (min) | Speedup |
| --- | --- | --- | --- | --- | --- | --- | --- |
| Proton broad-beam | Head 1 | 250.6 | 8.8 | 7.9 | 938.3 | 4.5 | 106.6 |
| | Head 2 | 124.3 | 9.7 | 3.5 | 973.5 | 2.1 | 99.9 |
| | Lung 1 | 361.1 | 6.2 | 16.2 | 744.0 | 8.1 | 119.8 |
| Carbon-ion broad-beam | Head 1 | 129.6 | 0.4 | 94.8 | 242.9 | 8.9 | 639.2 |
| | Head 2 | 151.1 | 0.4 | 99.9 | 265.9 | 9.5 | 633.1 |
| | Lung 1 | 177.2 | 0.3 | 169.7 | 301.4 | 9.8 | 1039.3 |
| Proton minibeam | Head 1 | 1000.0 | 23.5 | 11.8 | 452.3 | 36.9 | 19.2 |
| | Head 2 | 1000.0 | 28.2 | 9.9 | 496.3 | 33.6 | 17.6 |
| | Lung 1 | 3000.0 | 27.5 | 30.3 | 493.5 | 101.3 | 17.9 |
| Carbon-ion minibeam | Head 1 | 1000.0 | 1.4 | 202.8 | 149.1 | 111.8 | 108.8 |
| | Head 2 | 1000.0 | 1.1 | 252.5 | 131.8 | 126.5 | 119.8 |
| | Lung 1 | 1000.0 | 1.0 | 289.4 | 118.3 | 140.9 | 123.2 |

**Table 4. Runtime comparison between 56 threads TOPAS CPU and NVIDIA RTX A6000 GPU simulations for Head 1 proton ($6 \times 10^7$ histories) and carbon-ion ($3 \times 10^7$ histories) minibeam calculations across five voxel sizes.**

| Particle | Voxel dimensions (mm) | Total Voxels | TOPAS CPU time | RTX A6000 time | Speedup |
| --- | --- | --- | --- | --- | --- |
| Proton | 1.0 × 1.0 × 2.0 | 581,647 | 33.83 min | 1.99 min | 17.0 |
| | 0.5 × 0.5 × 2.0 | 2,316,435 | 39.79 min | 2.25 min | 17.7 |
| | 0.25 × 0.25 × 2.0 | 9,265,740 | 42.21 min | 2.24 min | 18.8 |
| | 0.1 × 0.1 × 2.0 | 57,910,875 | 51.52 min | 3.23 min | 16.0 |
| | 0.05 × 0.05 × 2.0 | 231,643,500 | 67.71 min | 5.03 min | 13.5 |
| Carbon | 1.0 × 1.0 × 2.0 | 581,647 | 7.76 h | 3.63 min | 128.3 |
| | 0.5 × 0.5 × 2.0 | 2,316,435 | 8.61 h | 3.83 min | 134.9 |
| | 0.25 × 0.25 × 2.0 | 9,265,740 | 9.78 h | 4.05 min | 144.9 |
| | 0.1 × 0.1 × 2.0 | 57,910,875 | 13.23 h | 5.71 min | 139.0 |
| | 0.05 × 0.05 × 2.0 | 231,643,500 | 20.12 h | 10.02 min | 120.5 |

**Table 5. Comparison of physical modeling capabilities, minibeam collimator support, GPU portability, and open-source status between MYGO and representative GPU Monte Carlo engines.**

| Feature | gPMC [7,8] | goCMC [11] | FRED [12,13] | MOQUI [15] | MYGO (this work) |
| --- | --- | --- | --- | --- | --- |
| Proton transport | Yes | No | Yes | Yes | Yes |
| Carbon-ion transport | No | Yes | Yes | No | Yes |
| Heavy-ion nuclear fragmentation | No* | Yes | Yes | No | Yes |
| Explicit minibeam collimator | No | No | No | No | Yes |
| Cross-platform GPU | Yes (OpenCL) | Yes (OpenCL) | Yes (OpenCL/CUDA) | No (CUDA) | Yes (SYCL) |
| Open-source availability | No | No | No | Yes | Yes |

# 4. Discussion

This study demonstrated the feasibility of a GPU accelerated Monte Carlo framework for proton and carbon-ion dose calculation across broad-beam and minibeam irradiation. MYGO showed close agreement with TOPAS in homogeneous water, with distal range differences below 0.11% for protons and 0.08% for carbon-ions, and maximum lateral Gaussian-core width differences of 1.10% and 0.39%, respectively. The slightly larger lateral discrepancy near the end of range for protons reflects the dominance of low energy multiple Coulomb scattering and large angle tail deflections, which are approximated via three node piecewise linear calibrations in the FE model. Agreement was also maintained in heterogeneous patient geometries, where broad-beam calculations achieved local 1%/1 mm gamma passing rates above 99.8%. Across all clinical plans, voxel level $1\sigma$ statistical uncertainties in both MYGO and TOPAS remained closely matched and well below 1%, confirming that the observed 1%/1 mm and 3%/0.1 mm gamma passing rates reflect physical transport agreement. These results indicate that the implemented electromagnetic and nuclear transport models can reproduce the principal dosimetric characteristics of the reference simulations over the investigated energies and geometries.

An important aspect of this work is the extension from conventional broad-beam irradiation to multi-slit collimator generated minibeams. Minibeam dose calculation presents additional challenges because narrow beamlets and low dose valleys are sensitive to lateral scattering, collimator interactions, and secondary particle transport. Small differences in particle angular distributions or beamlet positions may affect valley doses and the resulting spatial modulation. Table 5 summarizes the physical modeling capabilities, minibeam collimator support, GPU portability, and open-source availability of MYGO alongside representative GPU Monte Carlo engines. Existing GPU Monte Carlo engines have focused on conventional broad-beam proton or carbon-ion therapy [7–15], with no dedicated GPU Monte Carlo engine previously established for collimator-based minibeam dose calculation. Recent fast minibeam dose modeling has instead relied on analytic or semi-analytical approximations for proton minibeams [43]. MYGO directly addresses this gap by enabling full Monte Carlo minibeam dose calculation for both protons and carbon-ions on GPUs. To address these requirements, MYGO incorporates material-specific transport through the copper collimator and uses an Urban-based multiple scattering model for minibeam primary particles and copper-born fragments. Within patient CT minibeams, MYGO uses Urban transport for primary ions to preserve non-Gaussian peak valley modulation downstream of the collimator, with tail-calibrated segmented FE transport for secondary fragments to sustain high GPU parallel efficiency. In water, the engine reproduced the depth dependent PVDR and lateral dose profiles calculated by TOPAS. The patient comparisons further demonstrated agreement in the positions and amplitudes of the modulated dose structures, with local gamma passing rates exceeding 98% under the 3%/0.1 mm criterion. These findings support the use of MYGO for investigating spatially fractionated dose distributions and minibeam treatment planning in the evaluated configurations [28,29,44].

The GPU implementation also provided substantial computational acceleration relative to 56 threads TOPAS CPU simulations. On an NVIDIA RTX A6000, speedup factors ranged from 99.9–119.8 for proton broad-beam calculations, 633.1–1039.3 for carbon-ion broad-beam calculations, 17.6–19.2 for proton minibeams, and 108.8–123.2 for carbon-ion minibeams, respectively. The larger acceleration factors observed for carbon-ion primarily reflect their much lower throughput in the TOPAS CPU reference calculations, rather than a greater absolute GPU processing rate. Minibeam calculations generally exhibited lower GPU throughput than corresponding broad-beam simulations. This behavior is consistent with the additional transport through collimator materials and the associated particle interactions. In proton minibeam mode, the smaller relative speedup (17.6–19.2) additionally reflects higher TOPAS CPU primary history throughput due to rapid primary absorption within the copper collimator. Because resolving low dose minibeam valleys requires $10^9$ primary histories, GPU execution compresses several days CPU simulations to 33.6–140.9 min, enabling practical high statistics minibeam verification. Across the 398 times voxel expansion from 1.0 to 0.05 mm in Head 1, MYGO maintained 13.5–18.8 speedup for protons and 120.5–144.9 speedup for carbon-ions over 56 threads TOPAS. Although benchmarked here on a single NVIDIA GPU, the SYCL implementation can be ported to other GPU architectures, such as those from AMD and Intel.

Several limitations should also be considered. MYGO employs condensed history electromagnetic transport and precomputed nuclear interaction data rather than reproducing every component of the Geant4 transport process directly. Neutral particles and unsupported residual species are not explicitly transported, potentially affecting dose contributions associated with secondary radiation, such as out-of-field neutron dose. The extent of these effects may depend on particle energy, material composition and irradiation geometry. In addition, dose scoring is currently limited to physical dose-to-medium over the extracted energy range nuclear data using the 25 tissues Schneider CT calibration without non-biological high atomic number materials such as metallic implants. Furthermore, agreement with TOPAS represents consistency with a reference Monte Carlo implementation rather than independent experimental verification.

Within these limitations, MYGO provides a computational framework for studying proton and carbon-ion dose distributions in conventional and spatially fractionated irradiation. Its ability to reproduce both dose and minibeam modulation may be useful for simulation studies and treatment planning research requiring large numbers of particle histories. Moreover, because particle matter interactions are decoupled into modular, Geant4 extracted binary packages rather than hard coded in GPU transport kernels, the framework is theoretically applicable to additional therapeutic ion species like helium or oxygen ions simply by extracting the corresponding electromagnetic, multiple scattering, and nuclear interaction packages alongside minor species-specific configuration updates. Further work should include experimental dosimetric validation, evaluation across a broader range of patient anatomies, multiple GPU parallelization, and integration of linear energy transfer (LET) scoring and relative biological effectiveness dose calculation [45,46], which are particularly relevant for characterizing biological dose modulation between minibeam peaks and valleys. These developments would help establish the applicability of the framework to more demanding research and potential clinical workflows.

# 5. Conclusion

In this work, a GPU accelerated Monte Carlo dose calculation engine MYGO was developed for proton and carbon-ion broad-beam and minibeam irradiation. The engine demonstrated close agreement with TOPAS in water and clinical cases while achieving substantial computational acceleration. Thus, MYGO provides a rapid dose calculation tool for proton and carbon-ion broad-beam and minibeam radiotherapy.

# Code Availability

The source code and offline physics extraction scripts for MYGO are publicly available at https://github.com/vvuvv31/MYGO.